\documentclass[a4paper,usenatbib]{mnras}
\usepackage{graphicx}
\usepackage{amsmath}
\usepackage{amssymb}
\usepackage{algorithm}
\usepackage{algpseudocode}
\usepackage{bm}
\usepackage{hyperref}
\usepackage{placeins}  
\newcommand{\alttext}[1]{\par\vspace{2pt}\noindent\parbox{\linewidth}{\footnotesize Alt text: #1}\par}

\title[Conditional sampling for CMB lensing lightcones]{Conditional random field sampling for high-redshift extensions of lightcone simulations with application to CMB lensing}
\author[L. Fusari et al.]{
Lorenzo Fusari,$^{1}$
Niall Jeffrey$^{2,1}$
and Benjamin Joachimi$^{1}$
\\
$^{1}$Department of Physics and Astronomy, University College London, Gower Street, London WC1E 6BT, UK\\
$^{2}$Department of Physics \& King's Institute for Artificial Intelligence, King's College London, Strand, London WC2R 2LS, UK
}
\date{Accepted XXX. Received YYY; in original form ZZZ}

\begin{document}

\maketitle

\begin{abstract}
We present a conditional sampling method that extends an N-body simulation-based lightcone with lognormal matter shells up to last scattering, which enables accurate modelling of lensing by the cosmic microwave background (CMB). N-body lightcones that reach high redshift by replicating a simulation box repeat structures along the line of sight, which affects lensing statistics. At high redshift, however, the matter field is close to lognormal, and current CMB lensing analyses rest mainly on two-point statistics. Each new shell is drawn conditionally on the preceding shells within a chosen comoving correlation length, so that large-scale structure continues across the boundary. We validate the method on the Gower Street simulation suite, which samples hundreds of cosmologies. We keep its N-body shells up to $z \approx 2$, the range of the galaxy surveys the suite was designed for, and generate the shells beyond. The mean convergence power spectrum bias is consistent with zero ($-0.11\% \pm 0.15\%$ across a 60-simulation validation sample spanning $\sigma_8 \in [0.42, 1.26]$) over the multipole range $20 \leq \ell \leq 1500$. The method adds CMB lensing maps to existing simulation suites at a cost of about 15 CPU core-hours per realisation. The resulting lightcones share their low-redshift matter with the galaxy lensing maps of the same simulations, supporting joint galaxy and CMB lensing analyses, including simulation-based inference. With this paper we release the CMB lensing convergence maps of the $\sim$500 Gower Street simulations, together with the code.
\end{abstract}

\begin{keywords}
gravitational lensing: weak -- large-scale structure of Universe -- methods: numerical -- methods: statistical -- cosmic background radiation -- cosmological parameters
\end{keywords}

\section{Introduction}

Weak gravitational lensing of the cosmic microwave background (CMB) provides a powerful probe of large-scale structure \citep{Bartelmann2001,Lewis2006}, encoding information about the matter distribution along the line of sight from $z = 0$ to the surface of last scattering at $z \approx 1100$. The signal has now been measured at high significance: at $40\sigma$ by \textit{Planck} \citep{PlanckVIII2020}, at $43\sigma$ by the Atacama Cosmology Telescope (ACT) DR6 \citep{Qu2023ACTDR6}, and with a signal-to-noise ratio of 61 when ACT, the South Pole Telescope (SPT) and \textit{Planck} are combined \citep{Qu2026ACTSPTPlanck}. The statistical power of forthcoming experiments will demand percent-level control of theory and systematics. Realistic simulations of CMB lensing are essential for testing analysis pipelines, understanding systematic effects, and estimating covariances for current and future surveys including those by the Simons Observatory \citep{SimonsObservatory}, LiteBIRD \citep{LiteBIRD2023}, and SPT \citep{SPT2011,Prabhu2024SPT3G}.

N-body simulations provide the most accurate description of nonlinear structure formation \citep{SpringelGadget2005} but are computationally expensive. A lightcone built from them therefore either ends at a finite redshift or is continued to high redshift by replicating the simulation box, which repeats structures along the line of sight and affects lensing statistics \citep{Tokiwa2026}. CMB lensing, however, is sourced by all the matter out to last scattering, so the high-redshift part must be supplied in another way. The standard approach, used for example in the widely used full-sky lensing simulations of \citet{Takahashi2017}, is to stop the N-body shells at high redshift (typically at $z \gtrsim 7$, where linear theory is valid) and to fill the remaining path to the last scattering surface with lens shells whose surface density is an independent Gaussian random field drawn from the linear matter power spectrum. A similar construction is used in the recent full-sky CMB lensing simulations of \citet{Hamann2025}, with N-body shells up to $z = 12.61$ and Gaussian shells beyond. While computationally efficient, this approach generates the high-redshift shells independently of the matter at lower redshift. The matter field is correlated along the line of sight, and independent shells do not carry these correlations across the transition boundary, whatever the form of the low-redshift simulation: large-scale modes that are coherent at low redshift become uncorrelated with their high-redshift counterparts, potentially biasing integrated lensing statistics and higher-order correlations. This matters for joint analyses of CMB lensing and galaxy surveys, where the CMB lensing map must be consistent with the low-redshift matter that the galaxy maps trace.

\begin{figure}
\centering
\includegraphics[width=\columnwidth]{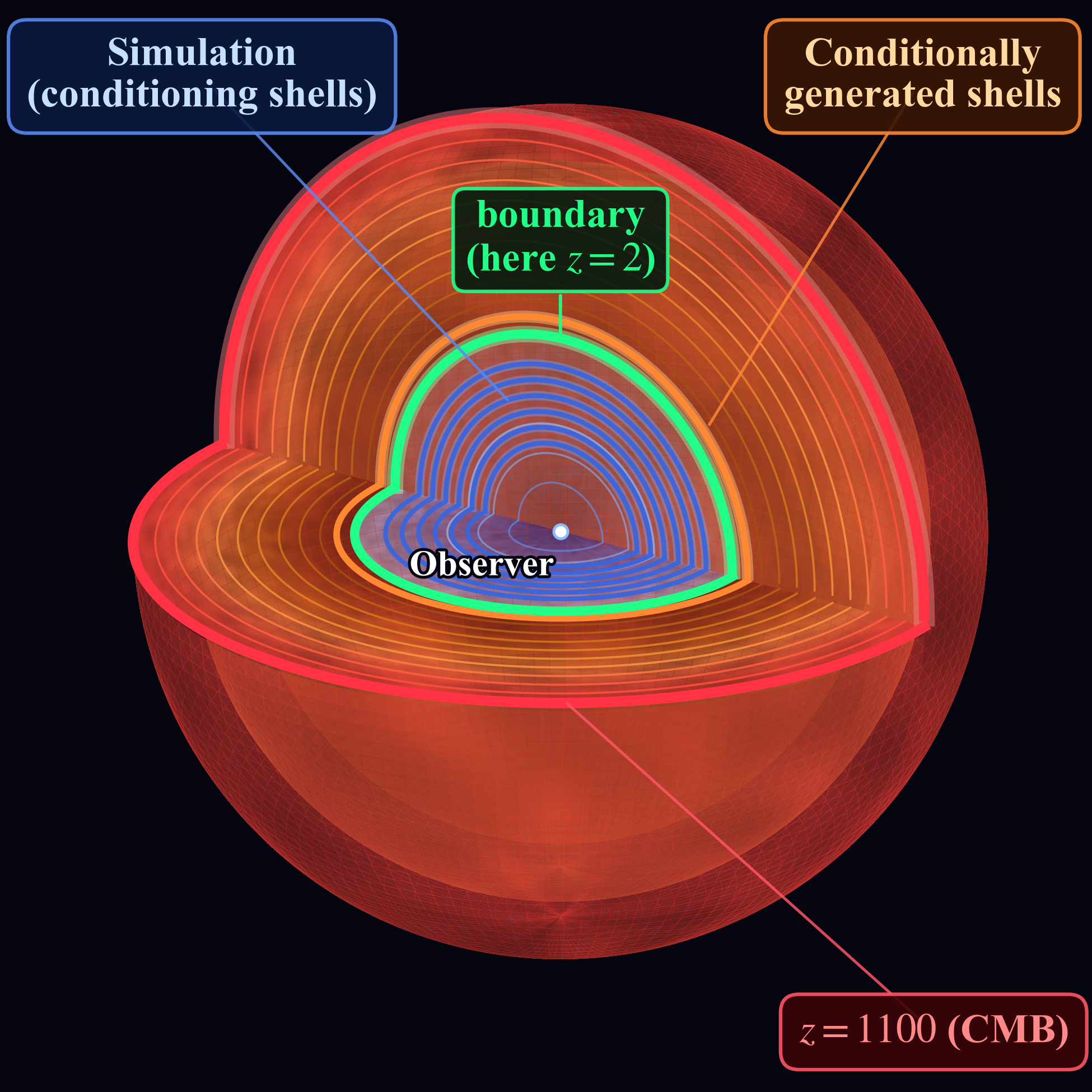}
\caption{Schematic of the extension method. The observer sits at the centre of a sequence of concentric spherical shells; one quadrant has been cut away to expose the layered structure. The base simulation (observer to $z \approx 2$, dark blue) provides the fully nonlinear structure; its final shells just inside the $z = 2$ boundary act as the conditioning shells read by the conditional sampler. Each new matter shell beyond $z = 2$ (orange) is then conditionally generated, out to the last scattering surface at $z = 1100$ (CMB). The boundary redshift is an input of the method; $z = 2$ is the value used in this work. The number of conditioning shells is not fixed: each new shell is conditioned on all preceding shells within a correlation length $\Delta\chi_{\rm corr}$.}
\label{fig:lightcone_schematic}
\alttext{A three-dimensional cut-away view of nested spherical shells around a central point labelled Observer. The inner shells, in blue, are labelled as the simulation (conditioning shells). A green sphere marks the boundary at redshift 2. Beyond it, orange shells are labelled as conditionally generated shells, and the outermost red sphere is labelled redshift 1100, the CMB.}
\end{figure}

\begin{figure*}
\centering
\includegraphics[width=\textwidth]{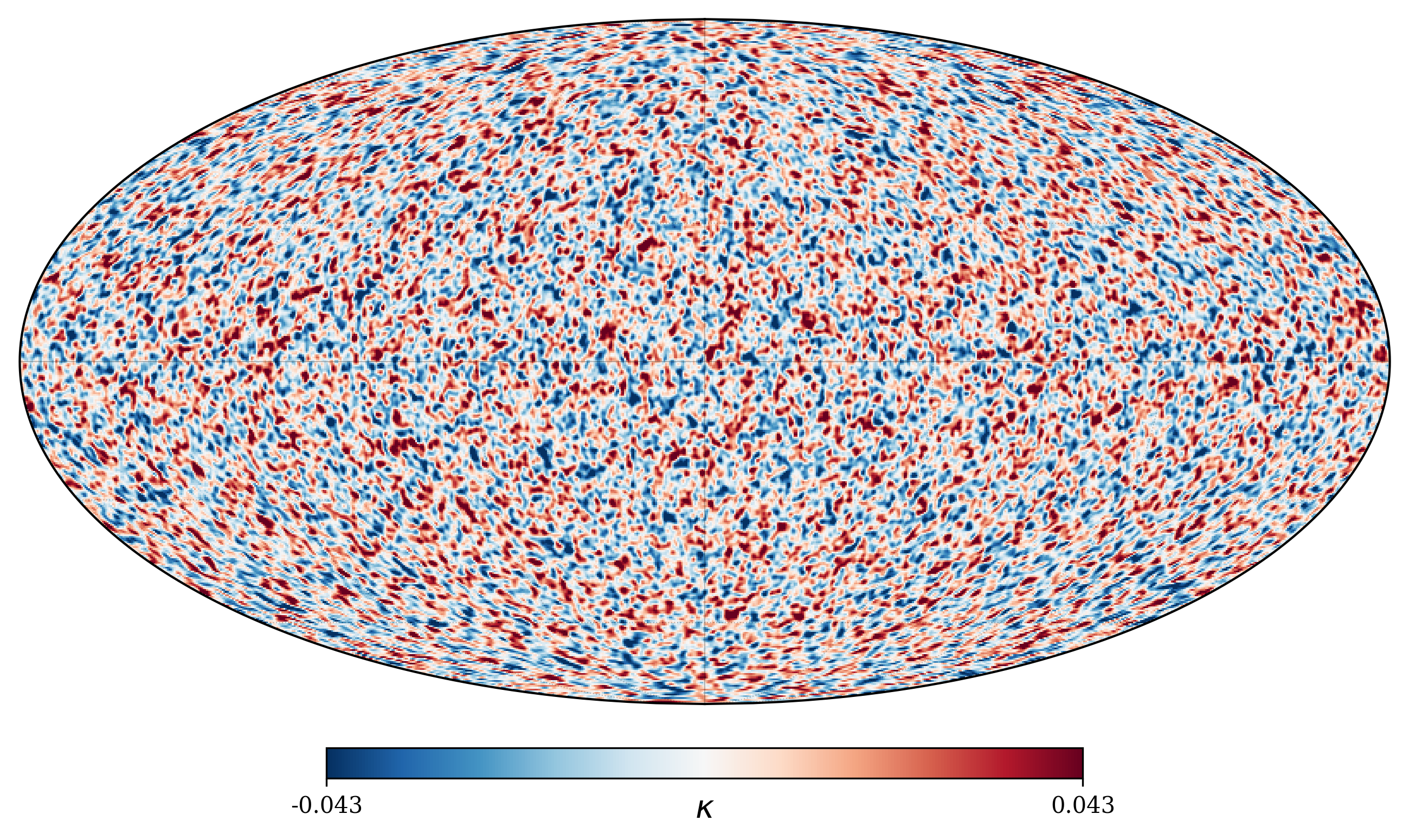}
\caption{Full-sky CMB lensing convergence map $\kappa$ produced by the released pipeline, shown as a Mollweide projection. The map combines a Gower Street N-body simulation ($\sigma_8 = 1.03$, $\Omega_m = 0.22$) at $z < 2$ with the conditional extension to the last scattering surface at $z_{\rm src} = 1100$. The underlying HEALPix resolution is $N_{\rm side} = 2048$ (pixel size $\sim 1.7$ arcmin); for display only, the map is smoothed with a Gaussian beam of FWHM $= 1^\circ$, comparable to the resolution of the full-sky image, so that the large-scale structure is visible. The power spectra of maps produced this way are validated in Section~\ref{sec:power}.}
\label{fig:final_kappa_map}
\alttext{An oval full-sky map filled with small red and blue patches of positive and negative convergence, spread evenly over the whole sky with no visible seams or edges. A colour bar below runs from -0.043 in blue to 0.043 in red.}
\end{figure*}

Two properties of the problem make a different route possible. At high redshift the matter field is approximately lognormal (\citealt{Coles1991}; Section~\ref{sec:lognormal}), and CMB lensing analyses rest mainly on two-point statistics \citep{PlanckVIII2020,Qu2023ACTDR6}, which lognormal shells with the correct spectra reproduce by construction. The high-redshift part of the lightcone can therefore be generated as lognormal shells, as in GLASS \citep[Generator for Large Scale Structure;][]{TessoreGLASS2023}, provided that the new shells are consistent with the simulation. We achieve this by conditional sampling: each new shell is drawn conditionally on the shells that precede it, starting from the N-body shells at the boundary (Figure~\ref{fig:lightcone_schematic}), so that large-scale structure continues across the boundary and the cross-shell correlations follow the theoretical power spectra. The approach uses standard conditional Gaussian techniques \citep{Rasmussen2006}; in cosmology, the same principle underlies constrained realisations of Gaussian random fields \citep{HoffmanRibak1991}. Figure~\ref{fig:final_kappa_map} shows the end result, a full-sky CMB lensing convergence map built from an N-body lightcone that terminates at $z \approx 2$.

The motivation is the joint analysis of galaxy surveys and CMB lensing. Galaxy surveys constrain cosmology with three two-point functions of galaxy positions and shapes ($3\times2$pt). CMB lensing is sourced in part by the same matter, so its cross-correlations with galaxy positions and with galaxy shapes, together with its own power spectrum, add three more ($6\times2$pt). In the Dark Energy Survey Year 3 analysis with SPT and \textit{Planck} lensing, this reduced the uncertainty on $S_8 \equiv \sigma_8(\Omega_m/0.3)^{1/2}$ from 0.017 to 0.012, and the cross-correlations tested the galaxy measurements for systematic errors \citep{Abbott2023DESY3CMBLensing}. Simulation-based inference, in which the relation between cosmological parameters and summary statistics is learned from simulated maps, has recently produced cosmological constraints from the weak lensing data of the Dark Energy Survey \citep{Jeffrey2021DESSV,Jeffrey2024GowerStreet,Gatti2024DESSBI,Gatti2025DESSBI,Williamson2026DESSBI}, of KiDS-1000 \citep{Fluri2022KiDS,vonWietersheimKramsta2025KiDSSBI} and of the Hyper Suprime-Cam first-year survey \citep{Novaes2025HSCSBI}. Extending such simulations to the last scattering surface adds CMB lensing maps that share the low-redshift matter of the galaxy maps, so that the same realisations can serve joint galaxy and CMB lensing analyses.

This paper is organised as follows. Section~\ref{sec:methodology} presents the conditional sampling framework and its implementation within GLASS \citep{TessoreGLASS2023}. Section~\ref{sec:validation} validates the method on the Gower Street simulation suite and states the multipole range over which the maps are validated. Section~\ref{sec:discussion} discusses computational efficiency, limitations, and future extensions. Section~\ref{sec:conclusions} summarises our findings.

\section{Methodology}
\label{sec:methodology}

\subsection{Conditional sampling framework}\label{sec:framework}

We extend a lightcone shell by shell. Each new matter shell $\delta_s$, the projected overdensity in a thin redshift bin, is drawn from its distribution given the shells already in place,
\begin{equation}
    \delta_s \sim p\left(\,\cdot \mid \delta_{s-1}, \delta_{s-2}, \ldots\right),
    \label{eq:target}
\end{equation}
so that its correlations with the preceding shells, and with the N-body shells at the simulation boundary, are those of the matter field. In practice the conditioning is limited to the shells within a comoving correlation length $\Delta\chi_{\rm corr}$, chosen below.

\textit{Lognormal model.}\label{sec:lognormal} To make this distribution tractable, we model the matter shells as a correlated lognormal field \citep{Coles1991,Xavier2016,Clerkin2017}, as in GLASS \citep{TessoreGLASS2023},
\begin{equation}
    1 + \delta_i = \exp\left(g_i - \frac{\sigma_{g,i}^2}{2}\right),
    \label{eq:lognormal}
\end{equation}
where the $g_i$ are jointly Gaussian fields with zero mean and variance $\sigma_{g,i}^2$. For a simulation shell, the Gaussianised field is
\begin{equation}
    g_i = \ln(1 + \delta_i) - \langle \ln(1 + \delta_i) \rangle,
\end{equation}
which is approximately Gaussian; for a generated shell, $g_i$ is Gaussian by construction. After conditional sampling, new shells are transformed back to lognormal space with variance
\begin{equation}
    \sigma_g^2 = \sum_\ell \frac{2\ell + 1}{4\pi}\, C_\ell^{g_i g_i},
\end{equation}
where $C_\ell^{g_i g_i}$ is the angular power spectrum of $g_i$.

The lognormal model is suited to this task because the matter field is itself approximately lognormal: its one-point distribution is skewed towards dense regions, as in the model. Two further properties are convenient. The density stays positive, $\delta > -1$, and the angular power spectra of the $\delta_i$ and of the $g_i$ are related exactly, so that a target set of shell spectra fixes the spectra of the Gaussian fields. Because the $g_i$ are jointly Gaussian, the distribution in equation~(\ref{eq:target}) becomes a Gaussian conditional distribution, which can be sampled exactly.

\begin{figure*}
\centering
\includegraphics[width=\textwidth]{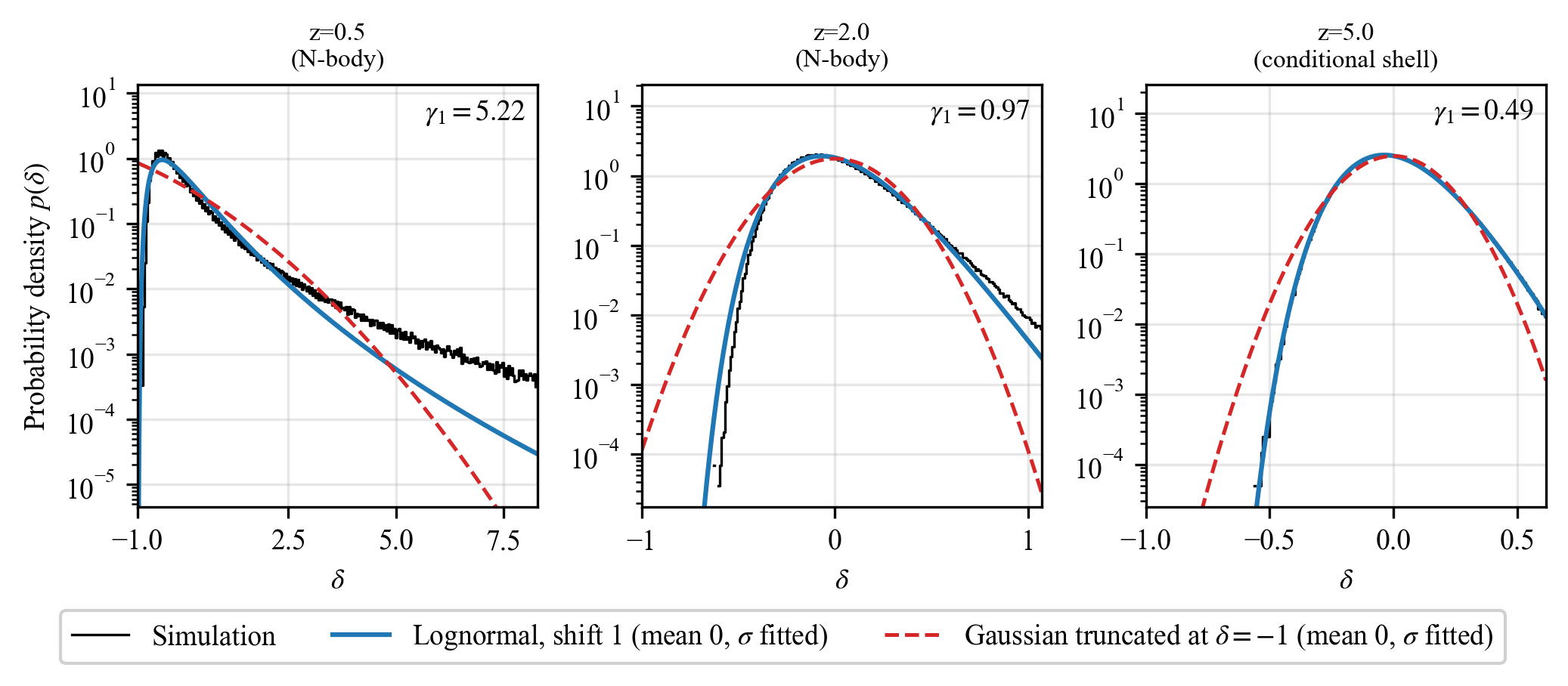}
\caption{Matter overdensity distributions at three redshifts spanning the transition from simulation to conditionally generated shells (one Gower Street realisation, analysed at $N_{\rm side} = 512$, where pixels average over the particle discreteness of the thin low-redshift shells). \textbf{Left, Centre}: N-body base shells at $z = 0.5$ and $z = 2.0$. \textbf{Right}: conditionally generated shell at $z = 5.0$, lognormal by construction. Black: histogram over the full range of each map. Blue: the lognormal form used by the method (shift 1, $1 + \delta = \exp(g - \sigma^2/2)$). Red dashed: a Gaussian truncated at $\delta = -1$, with its location set so that the truncated distribution has zero mean. Both curves have zero mean and a single width $\sigma$ fitted to the shell by maximum likelihood; the mean of each shell is within 0.006 of zero. The skewness $\gamma_1$ of each map is annotated.}
\label{fig:lognormality_ladder}
\alttext{Three panels of probability density against overdensity on a logarithmic vertical axis, for N-body shells at redshift 0.5 and 2.0 and a conditionally generated shell at redshift 5.0, with skewness 5.22, 0.97 and 0.49 annotated. Each panel shows the simulation histogram in black, a lognormal curve in blue and a truncated Gaussian in dashed red. At redshift 0.5 the simulation has a heavier high-density tail than both curves; at redshift 2.0 the lognormal follows the histogram closely while the Gaussian misses both tails; at redshift 5.0 the histogram and the lognormal overlap.}
\end{figure*}

Figure~\ref{fig:lognormality_ladder} tests this model across the transition from simulation shells to conditionally generated shells. The N-body base shells at $z = 0.5$ and $z = 2.0$ exhibit strongly skewed, non-Gaussian overdensity distributions, with skewness $\gamma_1 \approx 5$ at $z = 0.5$ decreasing to $\gamma_1 \approx 1$ at $z = 2.0$ (shown for a representative production realisation). The conditionally generated shell at $z = 5.0$ is lognormal by construction and exhibits small skewness ($\gamma_1 \lesssim 0.5$). This is not a change in field statistics but a consequence of the matter power spectrum amplitude decreasing with redshift, driving the variance $\sigma_g^2 \to 0$ and collapsing the lognormal distribution towards a Gaussian. This is also expected physically, because the density field is closer to linear at higher redshift. At $z = 2$, where the extension starts, the lognormal form follows the N-body distribution closely in its core (standard deviation $0.22$ against $0.23$), with a lighter high-density tail (skewness $0.68$ against $0.97$), and the Gaussianised field $g = \ln(1 + \delta)$ is close to Gaussian (skewness $0.24$). The truncated Gaussian cannot reproduce the skewed shape. At $z = 0.5$ the N-body tail is much heavier than the lognormal (skewness $5.2$ against $2.3$); this shell enters the convergence map directly and lies well outside the conditioning window at the boundary. The lognormal model is therefore a good description of the field beyond a boundary at $z \approx 2$, and this boundary is a conservative choice, because at any higher boundary the field is closer still to Gaussian.

\textit{Physical motivation.} Rather than generating independent fields at high redshift, we sample each new shell from its conditional distribution given the $K$ preceding shells (Figure~\ref{fig:lightcone_schematic}), preserving:
\begin{itemize}
    \item spatial correlations between adjacent shells;
    \item correct cross-power spectrum structure;
    \item continuity of large-scale modes across the simulation boundary.
\end{itemize}

\textit{Mathematical formulation.} Consider $K$ existing shells $s_i$ with $i = 1, \ldots, K$ and a target shell $s_{K+1}$. The conditional draw is made on the Gaussianised fields $g_i$, and the exponential map of equation~(\ref{eq:lognormal}) carries the conditioning over to the lognormal shells. GLASS generates its own shells with this same draw, each conditional on a number of preceding shells \citep{TessoreGLASS2023}; the difference here is that the shells given at the boundary come from an N-body simulation. At each multipole $\ell$ and each $m = -\ell, \ldots, \ell$, the spherical harmonic coefficients $a_{\ell m}$ of these fields follow a joint multivariate Gaussian:
\begin{equation}
    \begin{pmatrix} \bm{a}^{(1:K)}_{\ell m} \\ a^{(K+1)}_{\ell m} \end{pmatrix}
    \sim \mathcal{N}\left( \bm{0},
    \begin{pmatrix} \bm{\Sigma}_{11} & \bm{\Sigma}_{12} \\ \bm{\Sigma}_{12}^\top & \Sigma_{22} \end{pmatrix}
    \right).
\end{equation}

The covariance blocks ($\bm{\Sigma}_{11}$, the $K \times K$ covariance of the conditioning shells; $\bm{\Sigma}_{12}$, their cross-covariance with the target; $\Sigma_{22}$, the target variance) are populated with the angular power spectra of the fields $g_i$, derived via the exact lognormal relation (Section~\ref{sec:lognormal}) from the angular auto- and cross-power spectra of the matter shells computed with CAMB \citep{Lewis2000} without the Limber approximation:
\begin{align}
    [\bm{\Sigma}_{11}]_{ij} &= C_\ell^{g_i g_j}; \\
    [\bm{\Sigma}_{12}]_i &= C_\ell^{g_{(K+1)} g_i}; \\
    \Sigma_{22} &= C_\ell^{g_{(K+1)} g_{(K+1)}}. \label{eq:sigma22}
\end{align}

By Gaussian conditioning \citep{HoffmanRibak1991,Rasmussen2006}, the target shell distribution given the conditioning shells is
\begin{equation}
    a^{(K+1)}_{\ell m} \,\big|\, \bm{a}^{(1:K)}_{\ell m} \sim \mathcal{N}\left( \mu_{\ell m}, \, \sigma^2_\ell \right)
\end{equation}
with
\begin{align}
    \mu_{\ell m} &= \bm{\Sigma}_{12}^\top \bm{\Sigma}_{11}^{-1} \bm{a}^{(1:K)}_{\ell m}; \label{eq:cond_mean} \\
    \sigma^2_\ell &= \Sigma_{22} - \bm{\Sigma}_{12}^\top \bm{\Sigma}_{11}^{-1} \bm{\Sigma}_{12}. \label{eq:cond_var}
\end{align}

In practice the solution uses a small diagonal regularisation $\bm{\Sigma}_{11} + \varepsilon \bm{I}$, with $\varepsilon$ fixed at one per cent of the mean diagonal of $\bm{\Sigma}_{11}$ for all simulations (Algorithm~\ref{alg:conditional_sampling}), for numerical stability; its effect is included in all validation results. The regression vector $\bm{\Sigma}_{12}^\top \bm{\Sigma}_{11}^{-1}$ encodes how each conditioning shell contributes to predicting the target. Since cross-correlations decay with shell separation, the prediction is dominated by the shells nearest the target, although the individual weights need not be positive or decrease monotonically.

\begin{figure*}
\centering
\includegraphics[width=\textwidth]{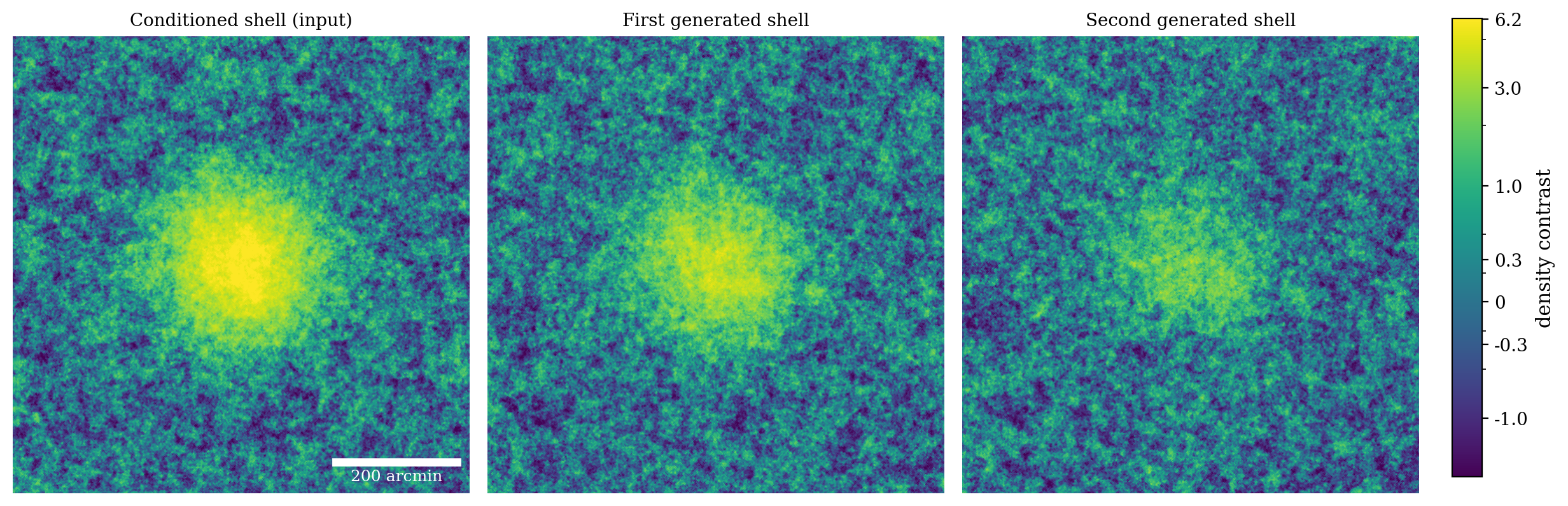}
\caption{A localised overdensity crossing the simulation boundary, at the production resolution ($N_{\rm side} = 2048$; pixel size $1.7$ arcmin). \textbf{Left}: matter shell with an artificial overdensity injected at the patch centre (FWHM $= 180$ arcmin, with a matching Gaussian line-of-sight profile across the base shells nearest the boundary, so the injected structure is coherent in three dimensions). \textbf{Centre}: first conditionally generated shell, conditioned on those base shells. \textbf{Right}: second conditionally generated shell, conditioned on the preceding shells. The overdensity reappears in the generated shells and fades with line-of-sight separation, following the decay of cross-shell correlations; the demonstration uses thin adjacent shells so that this decay is resolved across the two generated shells shown. Each panel spans $720 \times 720$ arcmin; the scale bar indicates $200$ arcmin. The colour scale uses asinh normalisation to render both the background structure and the injected feature simultaneously.}
\label{fig:overdensity_persistence}
\alttext{Three square sky patches side by side, titled conditioned shell (input), first generated shell and second generated shell, with a shared colour bar of density contrast from -1 to 6.2. A bright round overdensity sits at the centre of the left patch. The same feature appears at the centre of the middle patch, fainter, and is fainter again in the right patch, while the surrounding random structure differs from patch to patch. A scale bar on the left patch marks 200 arcmin.}
\end{figure*}

\textit{Propagation of structure across the boundary.} Figure~\ref{fig:overdensity_persistence} shows how the sampler carries a localised matter structure across the simulation boundary. An artificial three-dimensional overdensity is injected into the base shells nearest the boundary and these shells are used for the conditioning. In the successive conditionally generated shells the structure reappears and then fades with increasing line-of-sight separation: the sampler propagates the spatial correlations of the base simulation across the boundary and lets them decay at the rate set by the theoretical cross-shell covariance, exactly as a real overdensity decorrelates along the line of sight.

\textit{Correlation length selection.} The conditioning depth $K$ controls how many preceding shells inform the generation of each new shell. Shell correlations decay with redshift separation, so beyond some $K$ additional conditioning shells provide diminishing returns. However, the sensitivity to $K$ depends on the angular scales of interest, because large-angle modes trace structures that are coherent over several shells along the line of sight and so need a longer conditioning memory, whereas small-angle modes decorrelate within a single shell (Section~\ref{sec:hyperparameters}).

Section~\ref{sec:hyperparameters} quantifies this for conditioning depths $K \in \{1, 3, 5, 8\}$ across a subset of Gower Street simulations: sensitivity to $K$ is confined to the lowest multipoles and saturates by $K = 3$. Throughout this work we therefore adopt a comoving correlation length of $\Delta\chi_{\rm corr} = 400\ \mathrm{Mpc}/h$, which yields a conditioning depth of $K = 5$--$6$ at the $z \approx 2$ boundary, comfortably above the $K \geq 3$ threshold where the CMB lensing kernel receives its largest contributions, with $K$ set dynamically per shell thereafter.

\subsection{Implementation}
\label{sec:implementation}

\textit{GLASS framework.} We implement the method within GLASS \citep{TessoreGLASS2023}, which constructs full-sky lightcone simulations by discretising the past lightcone into radial shells. Each shell contains a HEALPix map \citep{Gorski2005} of projected matter overdensity $\delta_i(\hat{\bm{n}})$ integrated over redshift bin $[z_i^{\min}, z_i^{\max}]$.

Angular power spectra between shells are computed via CAMB \citep{Lewis2000} with the nonlinear matter power spectrum (HMcode-2020; \citealt{Mead2020}) and tophat window functions for each radial shell.

The spectra are those of the total matter (cold dark matter, baryons and massive neutrinos), as returned by the GLASS interface to CAMB. The spectra of the conditionally generated shells also include the HEALPix pixel window function, so that these shells are pixelised in the same way as the simulation shells.

\textit{Convergence construction.} Once all density shells $\delta_i(\hat{\bm{n}})$ have been generated (from the base N-body simulation and the conditional extension), the CMB lensing convergence map is assembled in the multi-plane Born approximation as the weighted sum
\begin{equation}
    \kappa(\hat{\bm{n}}) = \sum_i W_i^{\kappa}\,\delta_i(\hat{\bm{n}}),
\end{equation}
with lensing weight
\begin{equation}
    W_i^{\kappa} = \frac{3 \Omega_m H_0^2}{2 c^2} \, f_K(\chi_i)(1+z_i) \, \frac{f_K(\chi_* - \chi_i)}{f_K(\chi_*)} \, \Delta\chi_i,
\end{equation}
where $\chi_i = \chi(z_i)$, $\chi_* = \chi(z_* = 1100)$ is the comoving distance to last scattering, $\Delta\chi_i$ the comoving depth of shell $i$, and $f_K(\chi)$ the transverse comoving distance, with $f_K(\chi) = \chi$ for the flat cosmologies used here; in practice the sum is evaluated iteratively with the multi-plane recurrence of GLASS \citep{TessoreGLASS2023,Lewis2006}. Post-Born corrections to the convergence power spectrum are sub-percent over the scales considered here \citep{PrattenLewis2016}. The Born construction is therefore adequate for the intended accuracy. As an end-to-end check of the full construction, rather than of the Born step alone, we have also compared maps produced by our pipeline against ray-traced reference maps built from the Agora simulation \citep{Omori2024}: because Agora provides N-body shells out to $z = 8.6$, it supplies a ground truth for the $2 < z < 8.6$ portion of the redshift range that the conditional extension replaces, where departures from Gaussianity and coupling to the base simulation are largest, independent of any theoretical prescription. With the N-body boundary raised to $z = 4$ and $z = 5$, the mean bias of our extended map relative to the ray-traced reference over $20 \leq \ell \leq 1500$ is $-0.7$ per cent and $-0.6$ per cent, respectively (the statistic of Section~\ref{sec:power}), consistent with post-Born effects being negligible at the level of the power spectrum \citep{PrattenLewis2016}; a detailed comparison is left to future work.

The shell generation procedure is given by Algorithm~\ref{alg:conditional_sampling} (Appendix~\ref{app:algorithm}), combining the lognormal transformation, conditional Gaussian sampling, and shell-by-shell progression. Because each shell is generated sequentially and only the most recent $K$ shells need to be held in memory, convergence maps can be produced on-the-fly without writing intermediate density shells to disk, substantially reducing storage requirements for large simulation suites.

\section{Results}
\label{sec:validation}

\subsection{Gower Street simulations}

\begin{figure}
\centering
\includegraphics[width=\columnwidth]{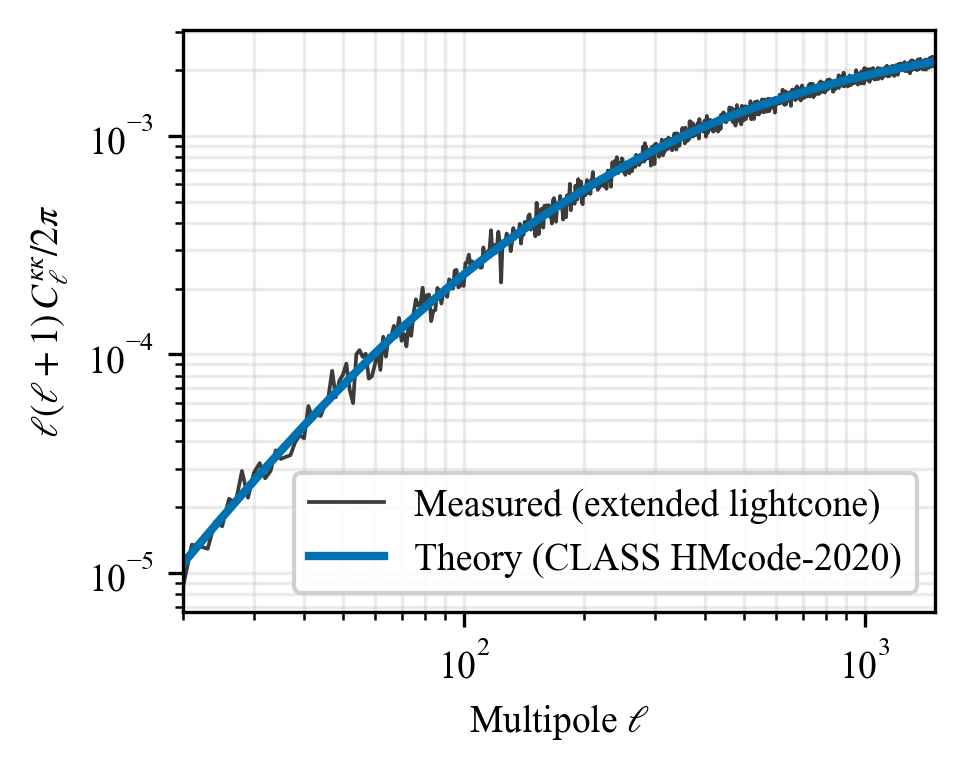}
\caption{Convergence power spectrum of a single extended lightcone (Gower Street simulation at $\sigma_8 = 0.79$, $N_{\rm side} = 2048$), measured over $20 \leq \ell \leq 1500$, against the CLASS HMcode-2020 theoretical expectation for the same cosmology. The low-$\ell$ scatter of the measured curve reflects the cosmic variance of a single realisation. The residuals of this comparison are quantified in Figure~\ref{fig:pilot_validation}.}
\label{fig:early_spectrum}
\alttext{A log-log plot of the scaled convergence power spectrum against multipole from 20 to 1500, rising from about $10^{-5}$ to about $2\times10^{-3}$. A thin dark measured curve follows a smooth blue theory curve over the whole range, with larger scatter at low multipoles.}
\end{figure}

We validate the method on a subset of the Gower Street suite \citep{Jeffrey2024GowerStreet} of full-sky N-body lightcone simulations, whose seven cosmological parameters (the matter density parameter $\Omega_m$, the matter fluctuation amplitude $\sigma_8$, the spectral index $n_s$ of the primordial power spectrum, the dimensionless Hubble parameter $h$, the physical baryon density $\Omega_b h^2$, the dark energy equation-of-state parameter $w$, and the sum of neutrino masses $\Sigma m_\nu$) were sampled with a mixed active-learning strategy. We use simulations from 193 onwards, with $\sigma_8 \in [0.42, 1.29]$. The validation sample in this section is 60 of them. Simulations were performed using PKDGRAV3 \citep{Potter2017} and projected onto HEALPix shells ($N_{\text{side}} = 2048$). Although the lightcones extend to $z \approx 49$, we take only the $z \lesssim 2$ region as N-body input. The suite was designed for galaxy surveys, and its lightcones are built by replicating a box of side $1.25\ \mathrm{Gpc}/h$, so at higher redshift a line of sight crosses the same structures more than once; this replication affects the statistics of lensing maps \citep{Tokiwa2026}. Beyond $z \approx 2$ the lognormal model describes the field well (Section~\ref{sec:lognormal}). Neutrinos are modelled as three degenerate massive species with total mass $\Sigma m_\nu$ and no massless species, with the same settings in the N-body initial conditions and in the CLASS theory computation. We extend each simulation to $z = 1100$ using 100 conditionally generated shells with $\Delta\chi_{\rm corr} = 400\ \mathrm{Mpc}/h$. Figure~\ref{fig:early_spectrum} shows the resulting convergence power spectrum for a representative extended lightcone against the theoretical expectation; the per-multipole and population-level agreement is quantified below.

For each simulation, all cosmological parameters, including the primordial amplitude $A_s$, are extracted directly from the simulation metadata and passed to CAMB to compute the shell spectra used for generation.

\subsection{Power spectrum validation}\label{sec:power}

The primary metric compares measured and theoretical convergence power spectra:
\begin{equation}
    R_\ell = \frac{\hat{C}_\ell^{\kappa\kappa}}{C_\ell^{\kappa\kappa,\text{theory}}}.
    \label{eq:ratio}
\end{equation}

\begin{figure*}
\centering
\includegraphics[width=\textwidth]{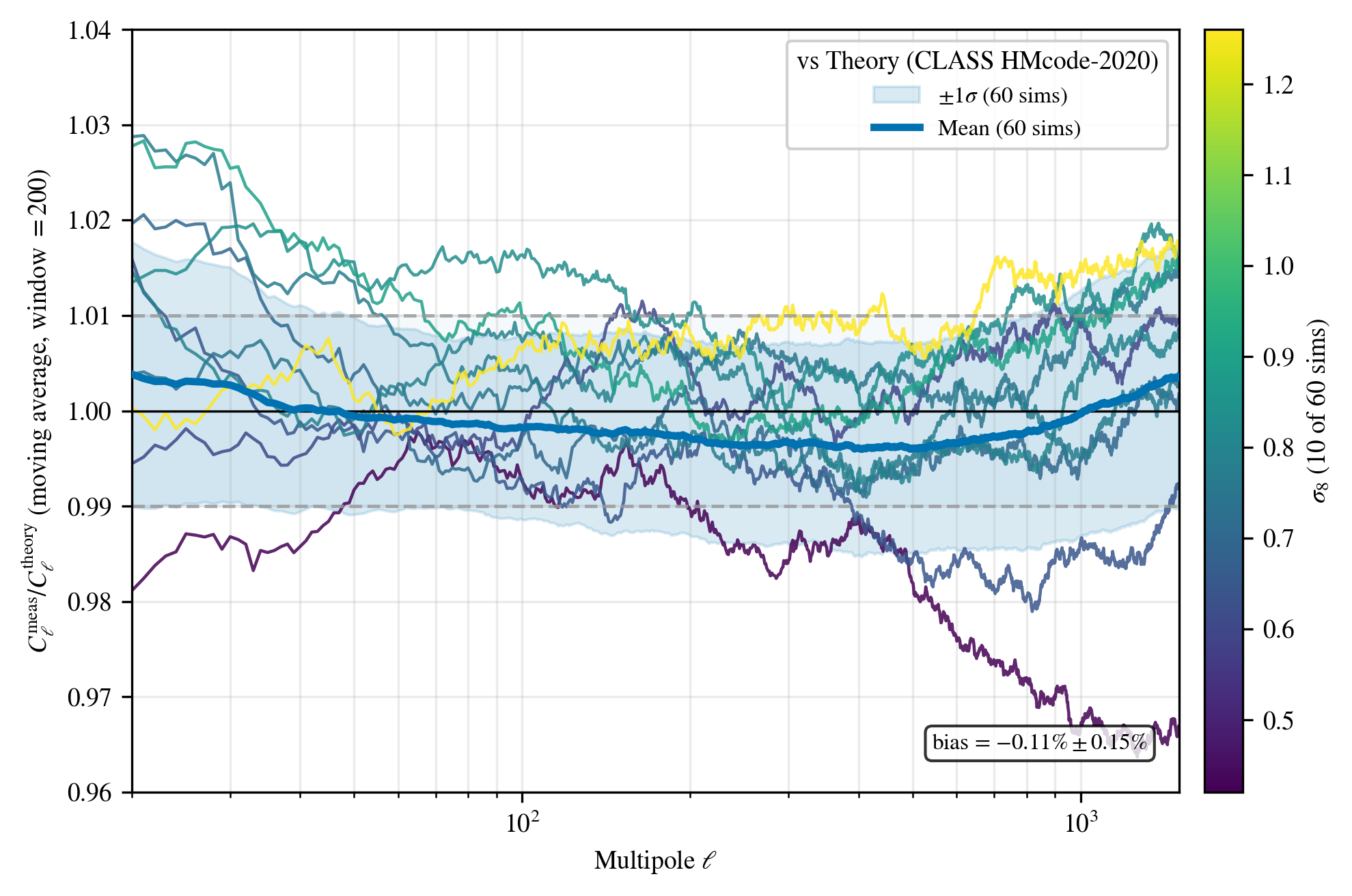}
\caption{Validation of the CMB lensing convergence (source at $z = 1100$) across 60 Gower Street simulations ($\Delta\chi_{\rm corr} = 400\ \mathrm{Mpc}/h$, $N_{\rm shells} = 100$, nonlinear total-matter shell spectra with the pixel window). The theory benchmark is CLASS HMcode-2020 with the pixel window of the maps applied and the shot noise of the simulation shells added. Moving average (window $w = 200$) of the ratio $R_\ell$ of equation~(\ref{eq:ratio}), mean (dark blue) and $\pm 1\sigma$ band across all 60 simulations, with ten individual simulations coloured by $\sigma_8$. The band, about $\pm 1.2$ per cent, is the scatter of single simulations. The mean bias is $-0.11\% \pm 0.15\%$; the error is the standard error of the mean, the standard deviation of the 60 per-simulation biases (1.1 per cent) divided by $\sqrt{60}$. It is consistent with zero across the full amplitude range of the suite.}
\label{fig:pilot_validation}
\alttext{A plot of the ratio of measured to theory power spectrum, smoothed with a moving average, against multipole from 20 to 1500 on a logarithmic axis, with the vertical axis from 0.96 to 1.04. A thick blue line shows the mean of 60 simulations, staying within about half a per cent of 1 at all multipoles, inside a light blue band for the scatter of single simulations. Ten thinner lines, one per simulation coloured by $\sigma_8$ from about 0.45 to 1.25, wander around the mean. Dashed grey lines mark 0.99 and 1.01, and a box gives the bias as -0.11 per cent plus or minus 0.15 per cent.}
\end{figure*}

The theory spectrum is computed with CLASS HMcode-2020 \citep{Blas2011CLASS,Mead2020}, because the Gower Street simulations are seeded with CLASS power spectra. The pixel window of the maps is applied to it and the shot noise of the simulation shells is added.
The validation range is $\ell \in [20, 1500]$; the upper limit is a conservative choice set by the resolution of the Gower Street simulations at $N_{\rm side} = 2048$. We measure the bias of each simulation as the mean over this range of the moving average of $R_\ell$ (window $w = 200$), minus one, and quote the mean of these biases over the 60 simulations with its standard error. Table~\ref{tab:validation_summary} lists this bias for the ten simulations drawn individually in Figure~\ref{fig:pilot_validation}; Figure~\ref{fig:pilot_validation} presents the aggregate result across all 60 simulations.

\begin{table}
\centering
\caption{Validation results for the ten simulations drawn individually in Figure~\ref{fig:pilot_validation}, chosen to cover the amplitude range of the 60-simulation Gower Street validation sample ($\sigma_8 \in [0.42, 1.26]$), using CLASS HMcode-2020 with $\Delta\chi_{\rm corr} = 400\ \mathrm{Mpc}/h$ and $N_{\rm shells}=100$ (the conditioning depth $K$ adapts per shell to maintain $\Delta\chi_{\rm corr}$). Bias is the per-simulation statistic of Section~\ref{sec:power}, the mean over $\ell \in [20, 1500]$ of the moving average of $R_\ell$ (equation~\ref{eq:ratio}; window $w = 200$), minus one; $S_8 \equiv \sigma_8(\Omega_m/0.3)^{1/2}$. Single simulations scatter by about 1 per cent; the mean over all 60 is $-0.11\% \pm 0.15\%$ (Figure~\ref{fig:pilot_validation}).}
\label{tab:validation_summary}
\begin{tabular}{cccc}
\hline
$\sigma_8$ & $\Omega_m$ & $S_8$ & Bias \\
\hline
0.42 & 0.48 & 0.53 & $-2.4\%$ \\
0.60 & 0.29 & 0.59 & $+0.5\%$ \\
0.65 & 0.40 & 0.75 & $-1.3\%$ \\
0.70 & 0.36 & 0.77 & $-0.3\%$ \\
0.75 & 0.25 & 0.68 & $+0.7\%$ \\
0.77 & 0.30 & 0.77 & $-0.1\%$ \\
0.79 & 0.27 & 0.76 & $+0.1\%$ \\
0.83 & 0.29 & 0.81 & $+1.1\%$ \\
0.90 & 0.30 & 0.90 & $+0.7\%$ \\
1.26 & 0.19 & 0.99 & $+1.2\%$ \\
\hline
\end{tabular}
\end{table}

Figure~\ref{fig:pilot_validation} shows all 60 validation simulations, spanning $\sigma_8 \in [0.42, 1.26]$. The mean bias is $-0.11\% \pm 0.15\%$ (standard error of the mean), consistent with zero. Single simulations scatter about the mean with a standard deviation of 1.1 per cent. The most visible departure is a high-$\ell$ decline for the lowest-amplitude cosmologies, likely a resolution property of the base simulations rather than of the extension.

\subsection{Hyperparameter optimisation}
\label{sec:hyperparameters}

We performed a systematic study of the conditioning depth $K \in \{1, 3, 5, 8\}$ and the number of conditionally generated shells $N_{\rm shells} \in \{25, 50, 75, 100\}$ across a subset of Gower Street simulations at fixed $N_{\rm side} = 2048$.

\textit{Conditioning depth.} Sensitivity to $K$ is confined to the lowest multipoles $\ell \in [20, 50]$, where large-scale modes correspond to structures physically extended along the line of sight and therefore require long conditioning memory to reproduce. The bias at $\ell \in [20, 50]$ decreases with $K$ and saturates by $K \geq 3$, where it is consistent with cosmic variance from the few tens of modes per multipole at $\ell \approx 20$. Further increasing $K$ yields no measurable improvement for $\ell > 50$. Physically, this reflects the radial coherence of the relevant modes: a mode at multipole $\ell$ in a shell at comoving distance $\chi$ has a transverse scale of order $\chi/\ell$ and decorrelates along the line of sight over a comparable distance, so the higher the multipole, the fewer neighbouring shells it spans. The physically meaningful quantity is therefore not $K$ itself but the comoving correlation length $\Delta\chi_{\rm corr}$, the comoving distance spanned by the conditioning window, which is directly comparable across simulation configurations and cosmologies. For our baseline setup ($\Delta\chi_{\rm corr} = 400\ \mathrm{Mpc}/h$, $N_{\rm shells} = 100$), the pipeline sets $K$ dynamically per shell as the number of preceding shells within $\Delta\chi_{\rm corr}$, up to a window of eight shells sized from the N-body shell spacing at the boundary: $K = 5$--$6$ at the $z \approx 2$ boundary and $K = 8$ through the bulk of the extension, where the thinner generated shells make the window span 220--400 Mpc/$h$, decreasing again where the shell spacing widens at the highest redshifts.

\begin{figure}
\centering
\includegraphics[width=\columnwidth]{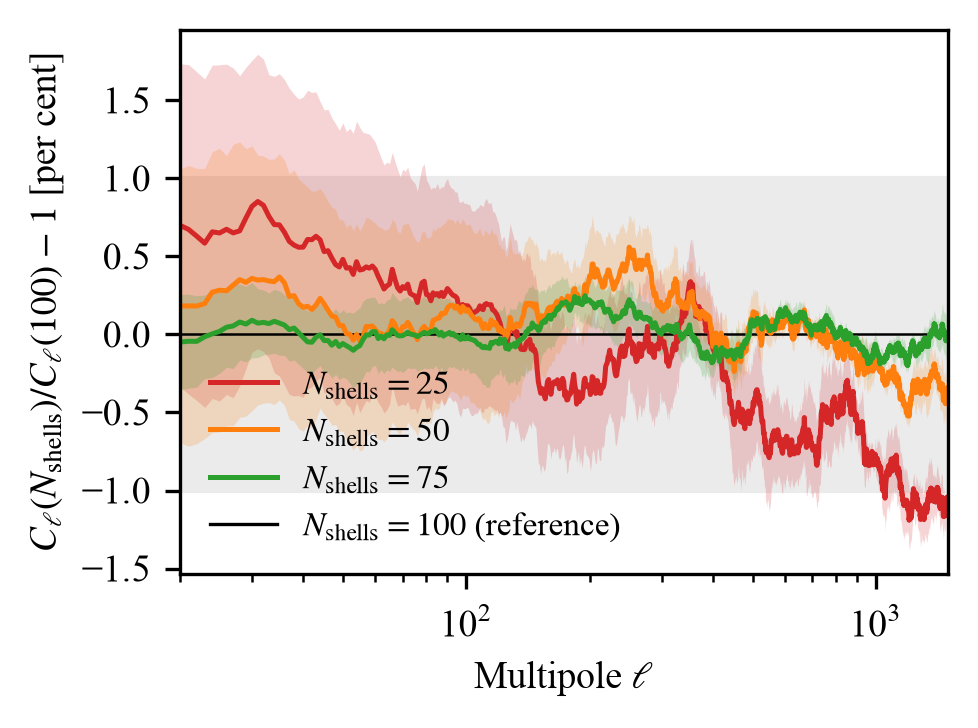}
\caption{Effect of the number of conditionally generated shells at fixed $\Delta\chi_{\rm corr} = 400\ \mathrm{Mpc}/h$: fractional difference (in per cent) between the CMB lensing convergence power spectrum for $N_{\rm shells} = 25$, 50 and 75 and that for $N_{\rm shells} = 100$, for the same five Gower Street simulations at $N_{\rm side} = 2048$ (moving average of width $\Delta\ell = 200$; lines show the mean and bands the standard deviation across simulations). The grey band marks $\pm 1$ per cent.}
\label{fig:nshells}
\alttext{A plot of the percentage difference in the CMB lensing power spectrum against multipole from 20 to 1500, for 25, 50 and 75 generated shells relative to 100, each line with a shaded band across five simulations and a grey band marking plus and minus 1 per cent. The 75-shell line stays close to zero at all multipoles. The 50-shell line stays within about half a per cent. The 25-shell line is up to about 1 per cent high at low multipoles and falls to about 1 per cent low above multipole 1000.}
\end{figure}

\textit{Shell count.} At fixed $\Delta\chi_{\rm corr} = 400\ \mathrm{Mpc}/h$, varying $N_{\rm shells}$ from 25 to 100 across Gower Street simulations spanning $\sigma_8 \in [0.63, 1.23]$ leaves the mean convergence power spectrum bias at $\ell \in [200, 500]$ stable within $0.2$ per cent across $N_{\rm shells} \in \{50, 75, 100\}$, with simulation-to-simulation scatter of $\sim 0.5\%$ dominating over any $N_{\rm shells}$ dependence, confirming $\Delta\chi_{\rm corr}$ as the cosmology-independent governing parameter (see Section~\ref{sec:discussion}). Shell discretisation sets an independent lower bound (Figure~\ref{fig:nshells}): relative to $N_{\rm shells} = 100$, the spectrum falls by about 1 per cent at $\ell > 1000$ for $N_{\rm shells} = 25$ and by about 0.3 per cent for $N_{\rm shells} = 50$, while $N_{\rm shells} = 75$ agrees to within 0.1 per cent across the validation range. We use $N_{\rm shells} = 100$ throughout the results presented above. A check at $N_{\rm shells} = 120$ on one simulation agrees with $N_{\rm shells} = 100$ to within 0.15 per cent at $\ell > 50$; below $\ell = 50$ the two differ by 3 per cent, comparable to the sampling variance there. This confirms that $N_{\rm shells} = 100$ is converged.

\section{Discussion}
\label{sec:discussion}

Conditional sampling enables CMB lensing mocks from existing moderate-redshift simulations without requiring or storing high-redshift N-body runs. For Gower Street, extending 100 shells to $z = 1100$ takes 33 to 39 minutes of wall-clock time for five realisations run side by side (median 35 minutes over the validation runs, including the computation of the shell spectra) on a single CPU node (128 cores) of Perlmutter at NERSC.
Generating high-redshift shells as independent Gaussian random fields \citep{Takahashi2017} is computationally efficient but does not preserve cross-shell correlations with the N-body shells, introducing discontinuities at the simulation boundary that our method addresses by construction.

The primary limitation of the approach is the lognormal approximation underlying the conditional sampling step. Conditioning assumes that the log-transformed shells are jointly Gaussian. This correctly reproduces the skewed one-point distribution of the density but only approximates its higher-order statistics, in particular at small scales where nonlinear mode coupling becomes significant \citep{Xavier2016}. Accordingly, the quantitative validation presented here is at the level of two-point statistics: the structure-propagation demonstration (Figure~\ref{fig:overdensity_persistence}) shows that map-level features cross the boundary coherently, but the fidelity of higher-order statistics in the extension region beyond the lognormal model has not yet been quantified, and applications sensitive to them should weigh this limitation; a dedicated higher-order comparison is left to future work.

The choice of $\Delta\chi_{\rm corr}$ as the governing parameter has a direct physical motivation. Cross-shell correlations in the lognormal density field decay with comoving separation on a scale set by the matter power spectrum correlation length, a physical scale that is broadly preserved across cosmologies within the Gower Street parameter volume. Using a raw conditioning depth $K$ would impose a shell-count-dependent correlation length that varies with cosmology (since the typical comoving shell spacing scales as $\chi(z_{\rm max})/N_{\rm shells}$ and differs across simulations), whereas $\Delta\chi_{\rm corr}$ directly targets the physical scale at which inter-shell correlations become negligible.

This is verified directly by the shell-count study of Section~\ref{sec:hyperparameters}: at fixed $\Delta\chi_{\rm corr}$, the $N_{\rm shells}$ dependence is undetectable against the simulation-to-simulation scatter above the shell-discretisation bound ($N_{\rm shells} \geq 75$), confirming that $\Delta\chi_{\rm corr}$ absorbs the relevant physics and $N_{\rm shells}$ is a free parameter once it is fixed. The practical consequence is that $\Delta\chi_{\rm corr} = 400\ \mathrm{Mpc}/h$ can be applied without re-tuning to any simulation suite within this cosmological prior, including Gower Street 2, the expanded version of the Gower Street suite. The pipeline adapts $K$ dynamically per shell to this physical correlation length, up to the eight-shell window ($K = 5$--$8$ from the boundary through the bulk of the extension for our baseline, $N_{\rm shells} = 100$).

The full-sky map of Figure~\ref{fig:final_kappa_map} combines the Gower Street N-body region at $z < 2$ with the conditional sampler extension to the last scattering surface at $z_{\rm src} = 1100$, and, because its $z < 2$ part comes from the same N-body lightcone as the weak-lensing and clustering maps of that simulation, it can be cross-correlated with them directly.

A concrete direction for future improvement is to calibrate the lognormal shift of each shell against N-body shells, as a function of cosmology, shell thickness, redshift and pixel scale; GLASS already accepts a shift for each shell. More generally, the transformation itself can be measured from the N-body shells, as has been done for lensing convergence maps \citep{Yu2016,Zhong2025}, and the GLASS formalism allows a general transformation \citep{TessoreGLASS2023}. Either change keeps the Gaussian copula of the field \citep{Scherrer2010} and alters only its one-point distribution. The Gaussian copula is itself an approximation for the evolved matter field \citep{Qin2020}, so the gain has to be measured against N-body shells.

The algorithm is simulation-agnostic: beyond Gower Street, we have exercised the pipeline end-to-end on the Agora simulation (Section~\ref{sec:implementation}) and in exploratory runs on CosmoGrid \citep{Kacprzak2023CosmoGrid}. The code release includes interface modules for Gower Street, Agora and CosmoGrid, and modules for other suites can be added on request. The method applies in the same way to Gower Street 2, the expanded version of the Gower Street suite \citep{Jeffrey2024GowerStreet}, which would provide thousands of CMB lensing realisations across an extended cosmological parameter space, supporting systematic studies for Simons Observatory \citep{SimonsObservatory}, LiteBIRD \citep{LiteBIRD2023}, and other forthcoming experiments.

\FloatBarrier

\section{Conclusions}
\label{sec:conclusions}

We have presented and validated a conditional sampling method for extending N-body lightcone simulations to high redshift for CMB lensing applications. Key results include:

\begin{enumerate}
    \item \textbf{Unbiased in the mean}: Convergence power spectra agree with CLASS HMcode-2020 theoretical predictions with a mean bias consistent with zero ($-0.11\% \pm 0.15\%$) across the validation range $20 \leq \ell \leq 1500$ at $\Delta\chi_{\rm corr} = 400\ \mathrm{Mpc}/h$, validated across a 60-simulation Gower Street sample spanning $\sigma_8 \in [0.42, 1.26]$.

    \item \textbf{Minimal conditioning suffices}: the conditioning depth matters only at $20 \leq \ell \leq 50$, where the bias stops changing by $K = 3$ at a level consistent with cosmic variance; we conservatively adopt a correlation length of $\Delta\chi_{\rm corr} = 400\ \mathrm{Mpc}/h$, which yields $K = 5$--$6$ at the simulation boundary for $N_{\rm shells} = 100$, with $K$ set dynamically per shell.

    \item \textbf{Computational efficiency}: About 15 CPU core-hours per realisation (five realisations in about 35 minutes on a single 128-core node).

    \item \textbf{Cosmology-independent parametrisation}: The physical correlation length $\Delta\chi_{\rm corr} = 400\ \mathrm{Mpc}/h$ provides a cosmology-independent governing parameter. Fixing $\Delta\chi_{\rm corr}$ and varying $N_{\rm shells}$ above the discretisation bound ($N_{\rm shells} \geq 75$) leaves the mean bias stable to $< 0.2$ per cent across simulations with different cosmologies, confirming that the method transfers across cosmological parameter space without re-tuning.
\end{enumerate}

The conditional sampler adds full CMB lensing capability to existing simulation suites at low computational cost and without requiring high-redshift N-body runs. In practice, a joint analysis makes three kinds of map from the matter shells of one simulation. GLASS turns the N-body shells into galaxy lensing maps for each tomographic bin and samples galaxy positions from the same shells; the extension presented here turns them into the CMB lensing map. Three kinds of map give six two-point functions ($6\times2$pt), all measured on a single realisation of the matter field. Repeated over a suite that samples the parameter space, such as Gower Street, they provide the training set for simulation-based inference. The method applies in the same way to Gower Street 2, the expanded version of the Gower Street suite, which would provide thousands of realisations across an extended cosmological parameter space for upcoming surveys. The code is available as the GLASS extension \texttt{glass.\allowbreak ext.\allowbreak extend} at \url{https://github.com/glass-dev/glass.ext.extend}.

\FloatBarrier

\section*{Acknowledgements}

We thank Marco Gatti for preparing Agora simulation data products, for access to computing time at the National Energy Research Scientific Computing Center (NERSC), and for suggestions that led to a faster implementation of the sampler. We thank Nicolas Tessore for his support in integrating the code with GLASS \citep{TessoreGLASS2023}, and note that he and Alex Hall had independently discussed extending GLASS lightcones in the context of super-sample covariances. This work made use of CAMB \citep{Lewis2000}, CLASS \citep{Blas2011CLASS}, HEALPix \citep{Gorski2005}, healpy \citep{Zonca2019}, NumPy \citep{Harris2020}, SciPy \citep{Virtanen2020} and Matplotlib \citep{Hunter2007}. The Gower Street simulations were generated under the DiRAC project p153 `Likelihood-free inference with the Dark Energy Survey' (ACSP255/ACSC1) using DiRAC (STFC) HPC facilities (\url{www.dirac.ac.uk}). Computations were performed at NERSC, a U.S. Department of Energy Office of Science User Facility operated under Contract No. DE-AC02-05CH11231, project m5099. LF is supported by the Science and Technology Facilities Council ST/W00674X/1 as part of the UCL Centre for Doctoral Training in Data-Intensive Science. NJ and BJ acknowledge support by the ERC-selected UKRI Frontier Research Grant EP/Y03015X/1. NJ acknowledges support from the King's AI+ Academic Fellowship at King's College London. The authors used an AI assistant to help optimise the analysis code; the authors checked all results and take full responsibility for the content.

\section*{Data availability}

The CMB lensing convergence maps of the Gower Street simulations, extended from $z \approx 2$ to $z = 1100$, are publicly available alongside the base simulations \citep{Jeffrey2024GowerStreet} at \url{http://www.star.ucl.ac.uk/GowerStreetSims/cmb_lensing/}. The release contains one full-sky HEALPix map ($N_{\rm side} = 2048$, FITS format) for each of the $\sim$500 realisations, in a folder named by its Gower Street simulation number, with a table of the simulation parameters and a list of checksums.

The conditional sampling implementation is publicly available as \texttt{glass.\allowbreak ext.\allowbreak extend}, an extension of GLASS, together with per-suite loaders enabling application to other simulation suites. The code release includes:

\begin{itemize}
    \item \textbf{Core algorithm}: Full implementation of conditional sampling for shell extension, including Gaussian conditioning, covariance matrix construction, and numerical stabilisation

    \item \textbf{Production pipeline}: End-to-end workflow from N-body lightcone input to extended CMB convergence maps. The conditionally generated shells can be produced on the fly during convergence integration without saving intermediate maps to disk, reducing storage requirements for users without access to large-scale storage facilities

    \item \textbf{Validation suite}: Scripts for power spectrum validation and systematic diagnostics

    \item \textbf{Documentation}: Installation and usage instructions
\end{itemize}

The repository can be found at \url{https://github.com/glass-dev/glass.ext.extend}, and the package can be installed with \texttt{pip install glass.ext.extend}. The code is designed to be simulation-agnostic and can be applied to any N-body lightcone simulation providing HEALPix matter shells and cosmological parameters. Users can customise the correlation length ($\Delta\chi_{\rm corr}$, from which the conditioning depth $K$ is set per shell), the configuration of the extension ($N_{\text{shells}}$, redshift grid), and lognormal parameters. The package includes unit tests for the sampler, the simulation loaders and the pipeline.

\bibliographystyle{mnras}
\bibliography{references}

@ARTICLE{TessoreGLASS2023,
       author = {{Tessore}, Nicolas and {Loureiro}, Arthur and {Joachimi}, Benjamin and {von Wietersheim-Kramsta}, Maximilian and {Jeffrey}, Niall},
        title = "{GLASS: Generator for Large Scale Structure}",
      journal = {The Open Journal of Astrophysics},
         year = 2023,
        month = mar,
       volume = {6},
          eid = {11},
        pages = {11},
          doi = {10.21105/astro.2302.01942},
       adsurl = {https://ui.adsabs.harvard.edu/abs/2023OJAp....6E..11T}
}

@ARTICLE{Jeffrey2024GowerStreet,
       author = {{Jeffrey}, N. and {Whiteway}, L. and {Gatti}, M. and {Williamson}, J. and {Alsing}, J. and {Porredon}, A. and {Prat}, J. and others},
        title = "{Dark Energy Survey Year 3 results: likelihood-free, simulation-based $w$CDM inference with neural compression of weak-lensing map statistics}",
      journal = {MNRAS},
         year = 2025,
        month = jan,
       volume = {536},
       number = {2},
        pages = {1303},
          doi = {10.1093/mnras/stae2629},
archivePrefix = {arXiv},
       eprint = {2403.02314},
 primaryClass = {astro-ph.CO}
}

@ARTICLE{Gatti2024DESSBI,
       author = {{Gatti}, M. and {Jeffrey}, N. and {Whiteway}, L. and {Williamson}, J. and others},
        title = "{Dark Energy Survey Year 3 results: simulation-based cosmological inference with wavelet harmonics, scattering transforms, and moments of weak lensing mass maps: validation on simulations}",
      journal = {Phys. Rev. D},
         year = 2024,
       volume = {109},
        pages = {063534},
          doi = {10.1103/PhysRevD.109.063534},
archivePrefix = {arXiv},
       eprint = {2310.17557},
 primaryClass = {astro-ph.CO}
}

@ARTICLE{Gatti2025DESSBI,
       author = {{Gatti}, M. and {Campailla}, G. and {Jeffrey}, N. and {Whiteway}, L. and others},
        title = "{Dark Energy Survey Year 3 results: simulation-based cosmological inference with wavelet harmonics, scattering transforms, and moments of weak lensing mass maps. II. Cosmological results}",
      journal = {Phys. Rev. D},
         year = 2025,
       volume = {111},
        pages = {063504},
          doi = {10.1103/PhysRevD.111.063504},
archivePrefix = {arXiv},
       eprint = {2405.10881},
 primaryClass = {astro-ph.CO}
}

@ARTICLE{vonWietersheimKramsta2025KiDSSBI,
       author = {{von Wietersheim-Kramsta}, M. and {Lin}, K. and {Tessore}, N. and {Joachimi}, B. and {Loureiro}, A. and {Reischke}, R. and {Wright}, A.~H.},
        title = "{KiDS-SBI: Simulation-based inference analysis of KiDS-1000 cosmic shear}",
      journal = {A\&A},
         year = 2025,
       volume = {694},
        pages = {A223},
          doi = {10.1051/0004-6361/202450487},
archivePrefix = {arXiv},
       eprint = {2404.15402},
 primaryClass = {astro-ph.CO}
}

@ARTICLE{Jeffrey2021DESSV,
       author = {{Jeffrey}, N. and {Alsing}, J. and {Lanusse}, F.},
        title = "{Likelihood-free inference with neural compression of DES SV weak lensing map statistics}",
      journal = {MNRAS},
         year = 2021,
       volume = {501},
       number = {1},
        pages = {954},
          doi = {10.1093/mnras/staa3594},
archivePrefix = {arXiv},
       eprint = {2009.08459},
 primaryClass = {astro-ph.CO}
}

@ARTICLE{Fluri2022KiDS,
       author = {{Fluri}, J. and {Kacprzak}, T. and {Lucchi}, A. and {Schneider}, A. and {Refregier}, A. and {Hofmann}, T.},
        title = "{Full $w$CDM analysis of KiDS-1000 weak lensing maps using deep learning}",
      journal = {Phys. Rev. D},
         year = 2022,
       volume = {105},
        pages = {083518},
          doi = {10.1103/PhysRevD.105.083518},
archivePrefix = {arXiv},
       eprint = {2201.07771},
 primaryClass = {astro-ph.CO}
}

@ARTICLE{Novaes2025HSCSBI,
       author = {{Novaes}, C.~P. and {Thiele}, L. and {Armijo}, J. and {Cheng}, S. and {Cowell}, J.~A. and {Marques}, G.~A. and {Ferreira}, E.~G.~M. and {Shirasaki}, M. and {Osato}, K. and {Liu}, J.},
        title = "{Cosmology from HSC Y1 weak lensing data with combined higher-order statistics and simulation-based inference}",
      journal = {Phys. Rev. D},
         year = 2025,
       volume = {111},
        pages = {083510},
          doi = {10.1103/PhysRevD.111.083510},
archivePrefix = {arXiv},
       eprint = {2409.01301}
}

@ARTICLE{Williamson2026DESSBI,
       author = {{Williamson}, J. and {Makinen}, T.~L. and {Porqueres}, N. and {Jeffrey}, N. and {Heavens}, A. and {Gatti}, M. and {Wandelt}, B.~D. and others},
        title = "{Dark Energy Survey Year 3 results: optimized $w$CDM simulation-based inference with weak lensing map-level hybrid statistics}",
      journal = {arXiv e-prints},
         year = 2026,
        month = jun,
          eid = {arXiv:2606.11309},
        pages = {arXiv:2606.11309},
archivePrefix = {arXiv},
       eprint = {2606.11309},
          doi = {10.48550/arXiv.2606.11309}
}

@ARTICLE{Clerkin2017,
       author = {{Clerkin}, L. and {Kirk}, D. and {Manera}, M. and {Lahav}, O. and {Abdalla}, F. and {Amara}, A. and {Bacon}, D. and others},
        title = "{Testing the lognormality of the galaxy and weak lensing convergence distributions from Dark Energy Survey maps}",
      journal = {MNRAS},
         year = 2017,
       volume = {466},
       number = {2},
        pages = {1444},
          doi = {10.1093/mnras/stw2106},
archivePrefix = {arXiv},
       eprint = {1605.02036},
 primaryClass = {astro-ph.CO}
}

@ARTICLE{Tokiwa2026,
       author = {{Tokiwa}, A. and {Bayer}, A.~E. and {Armijo}, J. and {Liu}, J. and {Terasawa}, R. and {Thiele}, L. and {Alvarez}, M. and {Blot}, L. and {Takada}, M.},
        title = "{Impact of simulation box size for weak lensing: replication and super-sample effects}",
      journal = {JCAP},
         year = 2026,
       volume = {2026},
       number = {07},
        pages = {023},
          doi = {10.1088/1475-7516/2026/07/023},
archivePrefix = {arXiv},
       eprint = {2511.20423},
 primaryClass = {astro-ph.CO}
}

@ARTICLE{Takahashi2017,
       author = {{Takahashi}, Ryuichi and {Hamana}, Takashi and {Shirasaki}, Masato and {Namikawa}, Toshiya and {Nishimichi}, Takahiro and {Osato}, Ken and {Shiroyama}, Kosei},
        title = "{Full-sky Gravitational Lensing Simulation for Large-area Galaxy Surveys and Cosmic Microwave Background Experiments}",
      journal = {ApJ},
         year = 2017,
        month = nov,
       volume = {850},
       number = {1},
          eid = {24},
        pages = {24},
          doi = {10.3847/1538-4357/aa943d},
archivePrefix = {arXiv},
       eprint = {1706.01472},
 primaryClass = {astro-ph.CO}
}

@ARTICLE{Lewis2006,
       author = {{Lewis}, Antony and {Challinor}, Anthony},
        title = "{Weak Gravitational Lensing of the CMB}",
      journal = {Phys. Rep.},
         year = 2006,
        month = jun,
       volume = {429},
       number = {1},
        pages = {1-65},
          doi = {10.1016/j.physrep.2006.03.002},
archivePrefix = {arXiv},
       eprint = {astro-ph/0601594},
 primaryClass = {astro-ph}
}

@ARTICLE{Lewis2000,
       author = {{Lewis}, Antony and {Challinor}, Anthony and {Lasenby}, Anthony},
        title = "{Efficient Computation of Cosmic Microwave Background Anisotropies in Closed Friedmann-Robertson-Walker Models}",
      journal = {ApJ},
         year = 2000,
        month = aug,
       volume = {538},
       number = {2},
        pages = {473-476},
          doi = {10.1086/309179},
archivePrefix = {arXiv},
       eprint = {astro-ph/9911177},
 primaryClass = {astro-ph}
}

@ARTICLE{Gorski2005,
       author = {{G{\'o}rski}, K.~M. and {Hivon}, E. and {Banday}, A.~J. and {Wandelt}, B.~D. and {Hansen}, F.~K. and {Reinecke}, M. and {Bartelmann}, M.},
        title = "{HEALPix: A Framework for High-Resolution Discretization and Fast Analysis of Data Distributed on the Sphere}",
      journal = {ApJ},
         year = 2005,
        month = apr,
       volume = {622},
       number = {2},
        pages = {759-771},
          doi = {10.1086/427976},
archivePrefix = {arXiv},
       eprint = {astro-ph/0409513},
 primaryClass = {astro-ph}
}

@ARTICLE{Coles1991,
       author = {{Coles}, Peter and {Jones}, Bernard},
        title = "{A Lognormal Model for the Cosmological Mass Distribution}",
      journal = {MNRAS},
         year = 1991,
        month = jan,
       volume = {248},
        pages = {1-13},
          doi = {10.1093/mnras/248.1.1}
}

@ARTICLE{Xavier2016,
       author = {{Xavier}, Henrique S. and {Abdalla}, Filipe B. and {Joachimi}, Benjamin},
        title = "{Improving Lognormal Models for Cosmological Fields}",
      journal = {MNRAS},
         year = 2016,
        month = jul,
       volume = {459},
       number = {4},
        pages = {3693-3710},
          doi = {10.1093/mnras/stw874},
archivePrefix = {arXiv},
       eprint = {1602.08503},
 primaryClass = {astro-ph.CO}
}

@ARTICLE{Qin2020,
       author = {{Qin}, Jian and {Yu}, Yu and {Zhang}, Pengjie},
        title = "{The Copula of the Cosmological Matter Density Field is Non-Gaussian}",
      journal = {ApJ},
         year = 2020,
        month = jul,
       volume = {897},
       number = {1},
          eid = {105},
        pages = {105},
          doi = {10.3847/1538-4357/ab952f},
archivePrefix = {arXiv},
       eprint = {2006.06182},
 primaryClass = {astro-ph.CO}
}

@BOOK{Rasmussen2006,
       author = {{Rasmussen}, Carl Edward and {Williams}, Christopher K.~I.},
        title = "{Gaussian Processes for Machine Learning}",
         year = 2006,
    publisher = {MIT Press},
      address = {Cambridge, MA}
}

@ARTICLE{SpringelGadget2005,
       author = {{Springel}, Volker},
        title = "{The Cosmological Simulation Code GADGET-2}",
      journal = {MNRAS},
         year = 2005,
        month = dec,
       volume = {364},
       number = {4},
        pages = {1105-1134},
          doi = {10.1111/j.1365-2966.2005.09655.x},
archivePrefix = {arXiv},
       eprint = {astro-ph/0505010},
 primaryClass = {astro-ph}
}

@ARTICLE{Potter2017,
       author = {{Potter}, Douglas and {Stadel}, Joachim and {Teyssier}, Romain},
        title = "{PKDGRAV3: Beyond Trillion Particle Cosmological Simulations for the Next Era of Galaxy Surveys}",
      journal = {Computational Astrophysics and Cosmology},
         year = 2017,
        month = jun,
       volume = {4},
          eid = {2},
        pages = {2},
          doi = {10.1186/s40668-017-0021-1},
archivePrefix = {arXiv},
       eprint = {1609.08621},
 primaryClass = {astro-ph.IM}
}

@ARTICLE{Mead2020,
       author = {{Mead}, Alexander J. and {Brieden}, Simon and {Tr{\"o}ster}, Tilman and {Heymans}, Catherine},
        title = "{HMcode-2020: Improved Modelling of Non-Linear Cosmological Power Spectra with Baryonic Feedback}",
      journal = {MNRAS},
         year = 2021,
        month = jan,
       volume = {502},
       number = {1},
        pages = {1401-1422},
          doi = {10.1093/mnras/stab082},
archivePrefix = {arXiv},
       eprint = {2009.01858},
 primaryClass = {astro-ph.CO}
}

@ARTICLE{Blas2011CLASS,
       author = {{Blas}, Diego and {Lesgourgues}, Julien and {Tram}, Thomas},
        title = "{The Cosmic Linear Anisotropy Solving System (CLASS). Part II: Approximation schemes}",
      journal = {J. Cosmology Astropart. Phys.},
         year = 2011,
        month = jul,
       volume = {2011},
       number = {7},
          eid = {034},
        pages = {034},
          doi = {10.1088/1475-7516/2011/07/034},
archivePrefix = {arXiv},
       eprint = {1104.2933},
 primaryClass = {astro-ph.CO}
}

@ARTICLE{SimonsObservatory,
       author = {{Ade}, P. and {Aguirre}, J. and {Ahmed}, Z. and others},
        title = "{The Simons Observatory: Science Goals and Forecasts}",
      journal = {J. Cosmology Astropart. Phys.},
         year = 2019,
        month = feb,
       volume = {2019},
       number = {02},
          eid = {056},
        pages = {056},
          doi = {10.1088/1475-7516/2019/02/056},
archivePrefix = {arXiv},
       eprint = {1808.07445},
 primaryClass = {astro-ph.CO}
}

@ARTICLE{LiteBIRD2023,
       author = {{LiteBIRD Collaboration} and {Allys}, E. and {Arnold}, K. and others},
        title = "{Probing Cosmic Inflation with the LiteBIRD Cosmic Microwave Background Polarization Survey}",
      journal = {Progress of Theoretical and Experimental Physics},
         year = 2023,
        month = apr,
       volume = {2023},
       number = {4},
          eid = {042F01},
        pages = {042F01},
          doi = {10.1093/ptep/ptac150},
archivePrefix = {arXiv},
       eprint = {2202.02773},
 primaryClass = {astro-ph.IM}
}

@ARTICLE{SPT2011,
       author = {{Carlstrom}, J.~E. and {Ade}, P.~A.~R. and {Aird}, K.~A. and others},
        title = "{The 10 Meter South Pole Telescope}",
      journal = {PASP},
         year = 2011,
        month = may,
       volume = {123},
       number = {903},
        pages = {568-581},
          doi = {10.1086/659879},
archivePrefix = {arXiv},
       eprint = {0907.4445},
 primaryClass = {astro-ph.IM}
}

@ARTICLE{Prabhu2024SPT3G,
       author = {{Prabhu}, K. and {Raghunathan}, S. and {Millea}, M. and others},
        title = "{Testing the $\Lambda$CDM Cosmological Model with Forthcoming Measurements of the Cosmic Microwave Background with SPT-3G}",
      journal = {ApJ},
         year = 2024,
        month = sep,
       volume = {973},
       number = {1},
          eid = {4},
        pages = {4},
          doi = {10.3847/1538-4357/ad5ff1},
archivePrefix = {arXiv},
       eprint = {2403.17925},
 primaryClass = {astro-ph.CO}
}

@ARTICLE{PlanckVIII2020,
       author = {{Planck Collaboration} and {Aghanim}, N. and {Akrami}, Y. and {Ashdown}, M. and {Aumont}, J. and {Baccigalupi}, C. and others},
        title = "{Planck 2018 Results. VIII. Gravitational Lensing}",
      journal = {A\&A},
         year = 2020,
        month = sep,
       volume = {641},
          eid = {A8},
        pages = {A8},
          doi = {10.1051/0004-6361/201833886},
archivePrefix = {arXiv},
       eprint = {1807.06210},
 primaryClass = {astro-ph.CO}
}

@ARTICLE{Qu2023ACTDR6,
       author = {{Qu}, Frank J. and {Sherwin}, Blake D. and {Madhavacheril}, Mathew S. and {Han}, Dongwon and {Crowley}, Kevin T. and {Abril-Cabezas}, Irene and {Ade}, Peter A.~R. and others},
        title = "{The Atacama Cosmology Telescope: A Measurement of the DR6 CMB Lensing Power Spectrum and Its Implications for Structure Growth}",
      journal = {ApJ},
         year = 2024,
        month = feb,
       volume = {962},
       number = {2},
          eid = {112},
        pages = {112},
          doi = {10.3847/1538-4357/acfe06},
archivePrefix = {arXiv},
       eprint = {2304.05202},
 primaryClass = {astro-ph.CO}
}

@ARTICLE{Qu2026ACTSPTPlanck,
       author = {{Qu}, Frank J. and {Ge}, Fei and {Wu}, W. L. Kimmy and {Abril-Cabezas}, Irene and {Madhavacheril}, Mathew S. and {Millea}, Marius and {Ahmed}, Zeeshan and others},
        title = "{Unified and Consistent Structure Growth Measurements from Joint ACT, SPT, and Planck CMB Lensing}",
      journal = {Phys. Rev. Lett.},
         year = 2026,
        month = jan,
       volume = {136},
       number = {2},
          eid = {021001},
        pages = {021001},
          doi = {10.1103/k5yr-3h6d},
archivePrefix = {arXiv},
       eprint = {2504.20038},
 primaryClass = {astro-ph.CO}
}

@ARTICLE{Abbott2023DESY3CMBLensing,
       author = {{Abbott}, T. M. C. and {Aguena}, M. and {Alarcon}, A. and others},
        title = "{Joint analysis of Dark Energy Survey Year 3 data and CMB lensing from SPT and Planck. III. Combined cosmological constraints}",
      journal = {Phys. Rev. D},
         year = 2023,
        month = jan,
       volume = {107},
       number = {2},
          eid = {023531},
        pages = {023531},
          doi = {10.1103/PhysRevD.107.023531},
archivePrefix = {arXiv},
       eprint = {2206.10824},
 primaryClass = {astro-ph.CO}
}

@ARTICLE{Bartelmann2001,
       author = {{Bartelmann}, Matthias and {Schneider}, Peter},
        title = "{Weak Gravitational Lensing}",
      journal = {Phys. Rep.},
         year = 2001,
        month = jan,
       volume = {340},
       number = {4-5},
        pages = {291-472},
          doi = {10.1016/S0370-1573(00)00082-X},
archivePrefix = {arXiv},
       eprint = {astro-ph/9912508},
 primaryClass = {astro-ph}
}

@ARTICLE{Kacprzak2023CosmoGrid,
    author = {{Kacprzak}, T. and {Fluri}, J. and {Schneider}, A. and {Refregier}, A. and {Stadel}, J.},
    title = "{CosmoGridV1: a simulated $w$CDM theory prediction for map-level cosmological inference}",
    journal = {J. Cosmology Astropart. Phys.},
    year = 2023,
    volume = {2023},
    number = {2},
    pages = {050},
    doi = {10.1088/1475-7516/2023/02/050},
    archivePrefix = {arXiv},
    eprint = {2209.04662}
}

@ARTICLE{PrattenLewis2016,
       author = {{Pratten}, Geraint and {Lewis}, Antony},
        title = "{Impact of post-Born lensing on the CMB}",
      journal = {J. Cosmology Astropart. Phys.},
         year = 2016,
        month = aug,
       volume = {2016},
       number = {8},
          eid = {047},
        pages = {047},
          doi = {10.1088/1475-7516/2016/08/047},
archivePrefix = {arXiv},
       eprint = {1605.05662},
 primaryClass = {astro-ph.CO},
}

@ARTICLE{Omori2024,
       author = {{Omori}, Yuuki},
        title = "{Agora: Multicomponent simulation for cross-survey science}",
      journal = {MNRAS},
         year = 2024,
        month = may,
       volume = {530},
       number = {4},
        pages = {5030-5068},
          doi = {10.1093/mnras/stae1031},
archivePrefix = {arXiv},
       eprint = {2212.07420},
 primaryClass = {astro-ph.CO},
}

@ARTICLE{HoffmanRibak1991,
       author = {{Hoffman}, Yehuda and {Ribak}, Erez},
        title = "{Constrained Realizations of Gaussian Fields: A Simple Algorithm}",
      journal = {ApJ},
         year = 1991,
        month = oct,
       volume = {380},
        pages = {L5},
          doi = {10.1086/186160},
}

@ARTICLE{Scherrer2010,
       author = {{Scherrer}, Robert J. and {Berlind}, Andreas A. and {Mao}, Qingqing and {McBride}, Cameron K.},
        title = "{From Finance to Cosmology: The Copula of Large-Scale Structure}",
      journal = {ApJ},
         year = 2010,
       volume = {708},
        pages = {L9-L13},
          doi = {10.1088/2041-8205/708/1/L9},
archivePrefix = {arXiv},
       eprint = {0909.5187}
}

@ARTICLE{Yu2016,
       author = {{Yu}, Yu and {Zhang}, Pengjie and {Jing}, Yipeng},
        title = "{Fast generation of weak lensing maps by the inverse-Gaussianization method}",
      journal = {Phys. Rev. D},
         year = 2016,
       volume = {94},
       number = {8},
          eid = {083520},
        pages = {083520},
          doi = {10.1103/PhysRevD.94.083520},
archivePrefix = {arXiv},
       eprint = {1607.05007},
 primaryClass = {astro-ph.CO}
}

@ARTICLE{Zhong2025,
       author = {{Zhong}, Kunhao and {Bernstein}, Gary and {Boruah}, Supranta S. and {Jain}, Bhuvnesh and {Kobla}, Sanjit},
        title = "{Fast generation of weak lensing maps with analytical point transformation functions}",
      journal = {Phys. Rev. D},
         year = 2025,
       volume = {111},
       number = {10},
          eid = {103507},
        pages = {103507},
          doi = {10.1103/PhysRevD.111.103507},
archivePrefix = {arXiv},
       eprint = {2411.04759},
 primaryClass = {astro-ph.CO}
}

@ARTICLE{Hamann2025,
       author = {{Hamann}, Jan and {Kang}, Yuqi},
        title = "{Non-Gaussianity in CMB lensing from full-sky simulations}",
      journal = {J. Cosmology Astropart. Phys.},
         year = 2025,
       volume = {2025},
       number = {08},
          eid = {028},
        pages = {028},
          doi = {10.1088/1475-7516/2025/08/028},
archivePrefix = {arXiv},
       eprint = {2411.02774},
 primaryClass = {astro-ph.CO}
}

@ARTICLE{Zonca2019,
       author = {{Zonca}, A. and {Singer}, L. and {Lenz}, D. and {Reinecke}, M. and {Rosset}, C. and {Hivon}, E. and {Gorski}, K.},
        title = "{healpy: equal area pixelization and spherical harmonics transforms for data on the sphere in Python}",
      journal = {J. Open Source Softw.},
         year = 2019,
       volume = {4},
       number = {35},
        pages = {1298},
          doi = {10.21105/joss.01298}
}

@ARTICLE{Harris2020,
       author = {{Harris}, C.~R. and {Millman}, K.~J. and {van der Walt}, S.~J. and {Gommers}, R. and {Virtanen}, P. and {Cournapeau}, D. and {Wieser}, E. and {Taylor}, J. and {Berg}, S. and {Smith}, N.~J. and {Kern}, R. and {Picus}, M. and {Hoyer}, S. and {van Kerkwijk}, M.~H. and {Brett}, M. and {Haldane}, A. and {del R{\'i}o}, J.~F. and {Wiebe}, M. and {Peterson}, P. and {G{\'e}rard-Marchant}, P. and {Sheppard}, K. and {Reddy}, T. and {Weckesser}, W. and {Abbasi}, H. and {Gohlke}, C. and {Oliphant}, T.~E.},
        title = "{Array programming with NumPy}",
      journal = {Nature},
         year = 2020,
       volume = {585},
       number = {7825},
        pages = {357-362},
          doi = {10.1038/s41586-020-2649-2}
}

@ARTICLE{Virtanen2020,
       author = {{Virtanen}, P. and {Gommers}, R. and {Oliphant}, T.~E. and {Haberland}, M. and {Reddy}, T. and {Cournapeau}, D. and {Burovski}, E. and {Peterson}, P. and {Weckesser}, W. and {Bright}, J. and {van der Walt}, S.~J. and {Brett}, M. and {Wilson}, J. and {Millman}, K.~J. and {Mayorov}, N. and {Nelson}, A.~R.~J. and {Jones}, E. and {Kern}, R. and {Larson}, E. and {Carey}, C.~J. and {Polat}, {\.I}. and {Feng}, Y. and {Moore}, E.~W. and {VanderPlas}, J. and {Laxalde}, D. and {Perktold}, J. and {Cimrman}, R. and {Henriksen}, I. and {Quintero}, E.~A. and {Harris}, C.~R. and {Archibald}, A.~M. and {Ribeiro}, A.~H. and {Pedregosa}, F. and {van Mulbregt}, P. and {SciPy 1.0 Contributors} and {Vijaykumar}, A. and {Bardelli}, A.~P. and {Rothberg}, A. and {Hilboll}, A. and {Kloeckner}, A. and {Scopatz}, A. and {Lee}, A. and {Rokem}, A. and {Woods}, C.~N. and {Fulton}, C. and {Masson}, C. and {H{\"a}ggstr{\"o}m}, C. and {Fitzgerald}, C. and {Nicholson}, D.~A. and {Hagen}, D.~R. and {Pasechnik}, D.~V. and {Olivetti}, E. and {Martin}, E. and {Wieser}, E. and {Silva}, F. and {Lenders}, F. and {Wilhelm}, F. and {Young}, G. and {Price}, G.~A. and {Ingold}, G.-L. and {Allen}, G.~E. and {Lee}, G.~R. and {Audren}, H. and {Probst}, I. and {Dietrich}, J.~P. and {Silterra}, J. and {Webber}, J.~T. and {Slavi{\v c}}, J. and {Nothman}, J. and {Buchner}, J. and {Kulick}, J. and {Sch{\"o}nberger}, J.~L. and {de Miranda Cardoso}, J.~V. and {Reimer}, J. and {Harrington}, J. and {Rodr{\'i}guez}, J.~L.~C. and {Nunez-Iglesias}, J. and {Kuczynski}, J. and {Tritz}, K. and {Thoma}, M. and {Newville}, M. and {K{\"u}mmerer}, M. and {Bolingbroke}, M. and {Tartre}, M. and {Pak}, M. and {Smith}, N.~J. and {Nowaczyk}, N. and {Shebanov}, N. and {Pavlyk}, O. and {Brodtkorb}, P.~A. and {Lee}, P. and {McGibbon}, R.~T. and {Feldbauer}, R. and {Lewis}, S. and {Tygier}, S. and {Sievert}, S. and {Vigna}, S. and {Peterson}, S. and {More}, S. and {Pudlik}, T. and {Oshima}, T. and {Pingel}, T.~J. and {Robitaille}, T.~P. and {Spura}, T. and {Jones}, T.~R. and {Cera}, T. and {Leslie}, T. and {Zito}, T. and {Krauss}, T. and {Upadhyay}, U. and {Halchenko}, Y.~O. and {V{\'a}zquez-Baeza}, Y.},
        title = "{SciPy 1.0: fundamental algorithms for scientific computing in Python}",
      journal = {Nature Methods},
         year = 2020,
       volume = {17},
       number = {3},
        pages = {261-272},
          doi = {10.1038/s41592-019-0686-2}
}

@ARTICLE{Hunter2007,
       author = {{Hunter}, J.~D.},
        title = "{Matplotlib: A 2D Graphics Environment}",
      journal = {Comput. Sci. Eng.},
         year = 2007,
       volume = {9},
       number = {3},
        pages = {90-95},
          doi = {10.1109/mcse.2007.55}
}

\onecolumn
\appendix

\section{Conditional shell generation algorithm}
\label{app:algorithm}

Algorithm~\ref{alg:conditional_sampling} gives the pseudocode for conditional shell generation. The implementation is available at \url{https://github.com/glass-dev/glass.ext.extend}.

\begin{algorithm}[H]
\caption{Conditional Shell Generation}
\label{alg:conditional_sampling}
\begin{algorithmic}[1]
\Require N-body shells $\{\delta_1, \ldots, \delta_N\}$, shell windows, conditioning length $\Delta\chi_{\rm corr}$, simulation cosmology (all parameters, including $A_s$, from the simulation's parameter file)
\Ensure Extended shells $\{\delta_{N+1}, \ldots, \delta_{N+M}\}$

\Statex \textbf{Stage 0: construct the target spectra (the sampler's input)}
\State Compute the total-matter shell spectra $\{C_\ell^{ij}\}$ with CAMB at the simulation's cosmology: the auto-spectrum of every shell, and the cross-spectra of all shell pairs within $\Delta\chi_{\rm corr}$ \Comment{the input spectra the conditionally generated shells must reproduce}
\State Convert $\{C_\ell^{ij}\} \rightarrow \{C_\ell^{g_i g_j}\}$, the angular power spectra of the Gaussian fields $g_i$, via the exact lognormal relation \Comment{so the lognormal shells reproduce $\{C_\ell^{ij}\}$ by construction}

\Statex \textbf{Initialisation}
\State $K_N \leftarrow$ number of N-body shells within $\Delta\chi_{\rm corr}$ of the boundary
\For{$i = N-K_N+1$ to $N$}
    \State $g_i \leftarrow \ln(1 + \delta_i) - \langle \ln(1 + \delta_i) \rangle$ \Comment{Transform to Gaussian space}
\EndFor
\State Initialise sliding window $\mathcal{W} \leftarrow (g_{N-K_N+1}, \ldots, g_N)$

\Statex \textbf{Shell generation loop}
\For{each new shell $s = N+1, \ldots, N+M$}
    \State $K_s \leftarrow$ number of shells within $\Delta\chi_{\rm corr}$ of shell $s$, at most the window size \Comment{$K$ is dynamic: varying shell count}
    \For{each multipole $\ell = 2, \ldots, \ell_{\max}$}
        \State Build $\bm{\Sigma}_{11}^{(\ell)}$ ($K_s \times K_s$) and $\bm{\Sigma}_{12}^{(\ell)}$ ($K_s$-vector) from $\{C_\ell^{g_i g_j}\}$
        \State $\Sigma_{22}^{(\ell)} \leftarrow C_\ell^{g_s g_s}$ \Comment{Target auto-variance, eq.~\ref{eq:sigma22}}
        \State Solve $\bm{A}^{(\ell)} \leftarrow (\bm{\Sigma}_{11}^{(\ell)} + \varepsilon \bm{I})^{-1} \bm{\Sigma}_{12}^{(\ell)}$ \Comment{Regression vector; $\varepsilon$ as in Section~\ref{sec:framework}}
        \State $\sigma_\ell^{2} \leftarrow \Sigma_{22}^{(\ell)} - \bm{\Sigma}_{12}^{(\ell)\top} \bm{A}^{(\ell)}$ \Comment{Conditional variance, eq.~\ref{eq:cond_var}}
        \For{each $m = 0, \ldots, \ell$}
            \State $\mu_{\ell m} \leftarrow \bm{A}^{(\ell)} \cdot \bm{a}_{\ell m}^{\mathcal{W}}$ \Comment{Conditional mean, eq.~\ref{eq:cond_mean}}
            \State $a_{\ell m}^{(s)} \sim \mathcal{N}(\mu_{\ell m},\, \sigma_\ell^{2})$
        \EndFor
    \EndFor
    \State $g_s \leftarrow \textsc{Alm2Map}(\{a_{\ell m}^{(s)}\})$
    \State $\sigma_g^2 \leftarrow \sum_\ell \frac{2\ell+1}{4\pi} C_\ell^{g_s g_s}$
    \State $\delta_s \leftarrow \exp\!\left(g_s - \tfrac{\sigma_g^2}{2}\right) - 1$ \Comment{Back to lognormal space}
    \State Update $\mathcal{W} \leftarrow$ the most recent $g_i$ within $\Delta\chi_{\rm corr}$ of the next shell, at most the window size \Comment{Slide window by one shell}
\EndFor
\end{algorithmic}
\end{algorithm}

\end{document}